\documentclass[11pt]{article}
\usepackage{color}
\usepackage{subfigure}
\usepackage{amsmath}
\usepackage{amssymb}
\usepackage{graphicx}
\usepackage{epstopdf}
\usepackage{cite}
\usepackage{enumerate}
\usepackage{amsthm}
\usepackage{amsfonts,mathrsfs}
\usepackage{geometry}
\usepackage{ifthen}
\usepackage{float}
\usepackage{bm}
\usepackage[utf8]{inputenc}
\usepackage[colorlinks,bookmarksopen,bookmarksnumbered,citecolor=blue, linkcolor=blue, urlcolor=blue]{hyperref}
\begin{document}
\title{\bf Freezing unified $(\alpha,\beta)$-relative entropy of imaginarity with real quantum channels}
\vskip0.1in
\author{
  \small Qingchen Tong$^1$, Yijie Zheng$^2$, Chuanfa Wu$^{1,3}$, Zhaoqi Wu$^1$\thanks{Corresponding author. E-mail: wuzhaoqi\_conquer@163.com}
  \\
{\small\it  1. Department of Mathematics, Nanchang University, Nanchang 330031, China}\\
{\small\it  2. Jiluan Academy, Nanchang University, Nanchang 330031,
China}\\
{\small\it  3. Institute of Quantum Computing and Software, School
of Computer Science and Engineering,}\\
{\small\it Sun Yat-sen University, Guangzhou 510006, China}
}\date{}
\maketitle
\noindent {\bf Abstract} {\small }\\
\indent Quantum imaginarity is one of the core quantum resources in
quantum information science. In this work, we investigate the
freezing behavior of the imaginarity monotone induced by the unified
$(\alpha,\beta)$-relative entropy under real quantum channels. For
qubit systems, we derive the closed-form expression of this monotone
via the Bloch vector representation and establish the necessary and
sufficient condition for its freezing. We prove that any real
channel that preserves imaginarity for all qubit states must be a
real unitary operation. For high-dimensional systems, we define two
special classes of $X$-states and characterize the structure of real
channels that freeze the imaginarity monotone while preserving the
$X$-structure. A four-dimensional $X$-state example is provided to
illustrate the derived freezing criterion. Our results extend the
freezing theory of quantum imaginarity
and offer a theoretical basis for experimental verification in linear optical platforms.\\


\noindent {\bf 1 Introduction} \\\hspace*{\fill}\\
\indent Complex numbers are far more than a calculational tool in quantum
mechanics; they form an indispensable cornerstone of its entire
mathematical formalism. Unlike classical physics, where complex
representations serve merely as a convenient device for treating
oscillatory, wave and electromagnetic phenomena \cite{Karam2020},
a consistent description of quantum states, unitary dynamics,
projective measurements and interference effects cannot be
formulated without imaginary units \cite{McKague2009,Aleksandrova2013,Landsman2017,Zeilinger1999RMP}.
For nearly a century, a foundational debate persisted over whether
real-valued quantum mechanics could in principle reproduce all observable
predictions, until recent theoretical and experimental advances
rigorously ruled out the real-standard formulation of quantum
theory \cite{OMTR,ZLYM,CWLP,WDFY}. These landmark results
establish that the imaginary component of quantum states carries
physically measurable content, justifying the treatment of quantum
imaginarity as a bona fide resource within a rigorous operational framework.

The resource theory of quantum imaginarity was first formalized with
real density matrices defined as free states \cite{AHGG}, and
physically consistent free operations have been shown to coincide
with channels admitting real Kraus operator decompositions
\cite{KWKD}. Since its establishment, the field has developed
rapidly, with a variety of imaginarity quantifiers been proposed
from different perspectives, including geometric distances,
information-theoretic divergences, and operational witnesses \cite{Lu2026PRA,Chen2023SCMP,GRAI,Du2025PRA,Li2025PRA,Zhang2025PLA,Fernandes2024PRL,Guo2025AQT,Guan2026AQT}.
Also, diverse operational scenarios have been explored: state conversion and operational conversion \cite{KWKD2,Guo2025SCMP,Kondra2023NJP,GuoG2026PRA}, quantification of quantum operations \cite{CFWW}, multipartite distributed scenarios \cite{Wu2024CommPhys}, relations between imaginarity and entanglement \cite{Sun2025PRA}, broadcasting of imaginarity \cite{Zhang2024PRA}, nonlocal and communication advantages \cite{Wei2024PRA,Bednorz2022PRA}, and state discrimination \cite{Zoratti2021PRA,GuoZ2026PRA}.
These advances lay a solid foundation for investigating the
dynamical evolution and practical utilization of imaginarity
resources. From an applied standpoint, the imaginary part of quantum
states is intrinsically tied to phase information, which underpins a
broad range of quantum technologies, from quantum key distribution
and precision measurement to universal quantum computation
\cite{Giovannetti2004PRL,Giovannetti2011NatPhoton,Arute2019Nature,Ye2026AQT,Ye2026arXiv}.


Among various classes of imaginarity measures, those derived from
relative entropies play a fundamental role, thanks to their firm
information-theoretic roots, rigorous monotonicity properties, and
intimate connections to operational tasks such as resource distillation
and state discrimination \cite{Petz2007,Hayashi2016,Chitambar2019RMP,Shi2025PRA}.
Building on the canonical von Neumann relative entropy of imaginarity,
subsequent works have extended this framework to Tsallis and R\'enyi
variants, each capturing different facets of imaginarity resources
by adjusting the sensitivity to small off-diagonal elements
\cite{Rastegin2013JSP,Zozor2013JPA,Xu2025PLA}.
The unified $(\alpha,\beta)$-relative entropy framework was
proposed by Wang et al.\cite{MEyy}, which encapsulates many well-established entropy
measures as special cases via parameter tuning, and two imaginarity
monotones were constructed from this generalized divergence\cite{WCFSX}.
Nevertheless, the freezing of such
unified relative entropy based imaginarity measures under real channels
remains largely unexplored.

The phenomenon of resource freezing, that is, the invariance of a
resource measure under the action of noisy free operations, is a
central topic in open quantum systems research, as it identifies
conditions under which resource degradation can be fully suppressed
even in the absence of active feedback control. This line of
research originated in coherence resource theory: the freezing of
coherence under local identical bit-flip operations was first
reported \cite{Bromley2015PRL}, and exact geometric freezing
conditions under strictly incoherent operations were subsequently
derived \cite{Yu2016PRA,Bai2024PhysScr}, along with extensive
explorations of freezing behavior under diverse noise channels and
measurement-based control schemes
\cite{Yang2016CPB,Silva2016PRL,Zhang2018PRL,Bu2016PRA}. More
recently, the freezing paradigm has been extended to imaginarity
resource theory. Freezing conditions for trace-distance and relative
entropy measures of imaginarity have been systematically
characterized, and it has been proven that freezing of the relative
entropy measure implies simultaneous freezing of all valid
imaginarity monotones, and the freezing conditions of several
imaginarity measures have been explored \cite{BKZZ,Han2024CPB}. In
particular, as a widely used state family in quantum information
processing with analytical tractability \cite{Ali2010PRA}, whose
block structure can be characterized via the block incoherent
operation framework \cite{Dey2020PRA}, the freezing criteria for
high-dimensional $X$-states via unified relative entropy of
imaginarity have not yet explored.

The structure of this paper is as follows. In Section 2, we review
the basic framework of the quantum resource theory of imaginarity
and the unified $(\alpha,\beta)$-relative entropy. In Section 3, we
investigate the freezing behavior of the imaginarity monotone
$M_{\alpha,\beta}^{H}(\rho)$ under real quantum channels for qubit
systems, derive the closed-form expression and establish the
necessary and sufficient condition for its freezing. In Section 4,
we consider a special class of high-dimensional $X$-states and
characterize the structure of real channels that preserve such
states. In Section 5, we illustrate our results through a
four-dimensional $X$-state example.
The conclusion is presented in Section 6.\\

\vskip0.1in

\noindent {\bf 2 Preliminaries}\\\hspace*{\fill}\\
\indent In what follows, we recap the framework of the resource
theory of quantum imaginarity. To begin with, let \(\mathcal{H}\)
stand for a \(d\)-dimensional Hilbert space,
\(\{|j\rangle\}_{j=1}^{d}\) be a given orthonormal basis in
\(\mathcal{H}\), $\mathcal{B}(\mathcal{H})$ the space of bounded
linear operators on $\mathcal{H}$, and $\mathcal{D}(\mathcal{H})
\subset \mathcal{B}(\mathcal{H})$ the set of density operators
(quantum states) on $\mathcal{H}$. Denote by $\rho^*$ the complex
conjugate of $\rho$, $\rho^T$ the transpose of $\rho$, and
$\rho^\dagger$ the conjugate transpose of $\rho$. We use $[d]$ to
denote the index set $\{1,2,\dots, d\}$.

A state $\rho \in \mathcal{D}(\mathcal{H})$
is defined as a free state if its matrix representation in the given
reference basis contains only real entries. Formally, $\rho$ is free if it
can be expanded as\cite{AHGG}
\[
\rho = \sum_{i,j=1}^{d} \rho_{ij} |i\rangle\langle j|,
\]
where $\rho_{ij} \in \mathbb{R}$ for all indices $i,j \in \{1,2,\dots, d\}$. We use $\mathcal{F}$ to denote the full set of real states defined on $\mathcal{H}$.
 One can readily verify that $\rho \in \mathcal{F}$ if and only if $\rho$ is invariant under transposition, i.e., $\rho^T = \rho$.

Before specifying the class of free operations, we first recall the
standard formalism of quantum operations and quantum channels. A
linear map $\Phi: \mathcal{B}(\mathcal{H}) \to
\mathcal{B}(\mathcal{H})$ is called a quantum operation if it is
completely positive and trace nonincreasing. Every quantum operation
admits a Kraus decomposition: there exists a family of operators
$\{K_k\}_{k=1}^n \subset \mathcal{B}(\mathcal{H})$, called Kraus
operators, such that for all $\rho \in \mathcal{D}(\mathcal{H})$,
$$
\Phi(\rho) = \sum_{k=1}^n K_k \rho K_k^\dagger.
$$
If the Kraus operators further satisfy the normalization condition
$$
\sum_{k=1}^n K_k^\dagger K_k = \mathbf{I},
$$
where $\mathbf{I}$ denotes the identity operator on $\mathcal{H}$,
then $\Phi$ is trace-preserving. A completely positive
trace-preserving (CPTP) map is called a quantum
channel\cite{Nielsen2000QCI}.

A quantum operation $ \Phi $ is a free
 operation if it forms a real operation, meaning every matrix element of
 its Kraus operators takes a real value in the fixed reference basis
\[
\langle i | K_k | j \rangle \in \mathbb{R},
\]
for all Kraus operator indices $k$ and all basis indices $ i,j \in
\{1, 2, \dots, d\} $\cite{AHGG}.

An imaginarity measure is a functional $ M: \mathcal{D}(\mathcal{H}) \to [0, +\infty) $ that obeys the following axiomatic properties\cite{AHGG}

(M1) Nonnegativity: $ M(\rho) \geq 0 $ for all $\rho\in\mathcal{D}(\mathcal{H})$, and $ M(\rho) = 0 $ holds if and only if $ \rho \in \mathcal{F} $.

(M2) Imaginarity monotonicity: for any real operation $ \Phi $, the inequality $ M(\Phi(\rho)) \leq M(\rho) $ is satisfied for all input states $\rho$.

(M3) \(M(\rho) \geq \sum_j p_j M(\rho_j)\), where \(\{K_j\}\) are real Kraus operators of a real quantum operation, \(p_j = \operatorname{tr}(K_j \rho K_j^\dagger)\) and \(\rho_j = \frac{K_j \rho K_j^\dagger}{p_j}\).

(M4) Convexity: for any family of quantum states $ \{\rho_j\} $ and any set of non-negative weights $ p_j $ normalized by $ \sum_j p_j = 1 $, the relation $ \sum_j p_j M(\rho_j) \geq M\left(\sum_j p_j \rho_j\right) $ holds.

(M5) Additivity: $ M(p\rho_1 \oplus (1 - p)\rho_2) = pM(\rho_1) + (1 - p)M(\rho_2) $ for any $ p \in (0, 1) $ and arbitrary states $\rho_1,\rho_2$.

It has been demonstrated that the pair of conditions (M2) and (M5) is logically equivalent to the pair (M3) and (M4)\cite{Xue2021QIP}. It follows that $ M $ constitutes a valid imaginarity measure as long as it satisfies axioms (M1), (M2) and (M5). Correspondingly, we call $ M $ an imaginarity monotone when it fulfills properties (M1), (M2), and (M4).
 For any quantum states $\rho,\sigma\in\mathcal{D}(\mathcal{H})$, $\alpha\in(0,1)$ and $\beta\in(0,1]$, the unified $(\alpha,\beta)$-relative entropy is defined as\cite{MEyy}
\begin{equation}
    D_{\alpha}^{\beta}(\rho \| \sigma) = \frac{1}{(\alpha-1)\beta}\left[ \left( \operatorname{tr}\left( \rho^\alpha \sigma^{1-\alpha} \right) \right)^\beta - 1 \right],
\end{equation}
and the imaginarity monotone induced by it is defined as\cite{WCFSX}

\begin{equation}\label{Equation1}
    M_{\alpha,\beta}^{H}(\rho) = D_{\alpha}^{\beta}(\rho \| \rho^*) = \frac{1}{(\alpha-1)\beta}\left[ \left( \operatorname{tr}\left( \rho^\alpha (\rho^*)^{1-\alpha} \right) \right)^\beta - 1 \right],
\end{equation}
where $\alpha\in(0,1)$ and $\beta\in(0,1]$. \\

\noindent {\bf 3 Freezing imaginarity monotone \( M_{\alpha,\beta}^{H}\) for qubit states}\\\hspace*{\fill}\\
\indent Consider a qubit state $\rho$ expressed in Bloch representation as
\[
\rho = \frac{1}{2}\left(\mathbf{I}_2 + \vec{r} \cdot \vec{\sigma}\right)
= \frac{1}{2}\begin{pmatrix}
1 + r_z & r_x - \mathrm{i}r_y \\
r_x + \mathrm{i}r_y & 1 - r_z
\end{pmatrix},
\]
where $\mathbf{I}_2$ is the $2\times2$ identity matrix,  $\vec{r} = (r_x, r_y, r_z)$ is a real vector with
$R = |\vec{r}| = \sqrt{r_x^2 + r_y^2 + r_z^2} \leq 1$ and
$\vec{\sigma} = (\sigma_x, \sigma_y, \sigma_z)$ with
\[
\sigma_x = \begin{pmatrix} 0 & 1 \\ 1 & 0 \end{pmatrix},\quad
\sigma_y = \begin{pmatrix} 0 & -\mathrm{i} \\ \mathrm{i} & 0 \end{pmatrix} \quad \text{and} \quad
\sigma_z = \begin{pmatrix} 1 & 0 \\ 0 & -1 \end{pmatrix}.
\]

In the following, we consider a real quantum channel
\(
\Phi(X) = \sum_{k=1}^{n} K_{k} X K_{k}^{\dagger}.
\)
Under the fixed basis $\{|i\rangle\}_{i=1}^{2}$, denote
\(
K_{k} = \sum_{i,j=1}^{2}q_{ij}^{(k)} |i\rangle\langle j|.
\)
Accordingly, the matrix form of $K_k$ in this basis is written as
$$
K_k =
\begin{pmatrix}
q_{11}^{(k)} & q_{12}^{(k)} \\
q_{21}^{(k)} & q_{22}^{(k)}
\end{pmatrix}.
$$
Let $\sigma = \Phi(\rho)$ be the output matrix. Then
\(
\sigma = \frac{1}{2}\left(\mathbf{I}_2 + r'_x\sigma_x + r'_y\sigma_y + r'_z\sigma_z\right),
\)
where the output Bloch vector $\vec{r}' = (r'_x, r'_y, r'_z)$ satisfies
\[
r'_x = \operatorname{Re}(M_{12}),\quad
r'_y = -\operatorname{Im}(M_{12}),\quad
r'_z = A-1 + C r_x + B r_z.
\]
Here,
\[
\begin{aligned}
A &= \sum_{k=1}^n \big((q_{11}^{(k)})^2 + (q_{12}^{(k)})^2\big),
&
B &= \sum_{k=1}^n  \big((q_{11}^{(k)})^2 - (q_{12}^{(k)})^2\big),\\[4pt]
C &= 2\sum_{k=1}^n  q_{11}^{(k)} q_{12}^{(k)},
&
M_{12} &= D + E r_z + F r_x + G r_y,
\end{aligned}
\]
with
\[
\begin{aligned}
D &= \sum_{k=1}^n  \big(q_{11}^{(k)}q_{21}^{(k)} + q_{12}^{(k)}q_{22}^{(k)}\big),
&
E &= \sum_{k=1}^n  \big(q_{11}^{(k)}q_{21}^{(k)} - q_{12}^{(k)}q_{22}^{(k)}\big),\\[4pt]
F &= \sum_{k=1}^n  \big(q_{12}^{(k)}q_{21}^{(k)} + q_{11}^{(k)}q_{22}^{(k)}\big),
&
G &=\mathrm{i}H= \mathrm{i}\sum_{k=1}^n \big(q_{12}^{(k)}q_{21}^{(k)} - q_{11}^{(k)}q_{22}^{(k)}\big),
\end{aligned}
\]
\[
\begin{aligned}
\|r'\|^2 &= {D^2 + (A-1)^2} + {2\left[ DF + (A-1)C \right] r_x + 2\left[ DE + (A-1)B \right] r_z} \\
&\quad + {(F^2 + C^2) r_x^2 + (E^2 + B^2) r_z^2 + 2\left(FE + C B\right) r_x r_z + H^2 r_y^2}.
\end{aligned}
\]

From the Bloch vector transformation under real quantum channels,
we find that \(H\) is bounded and that the imaginary part of the state
satisfies a simple linear scaling relation. We formalize this property
in the following lemma.

\indent {\bf Lemma 1}
 For any real quantum channel $\Phi$ with Kraus operators $\{K_k\}_{k=1}^n$, the coefficient
\[
H = \sum_{k=1}^n \big(q_{12}^{(k)}q_{21}^{(k)} - q_{11}^{(k)}q_{22}^{(k)}\big),
\]
satisfies $|H| \leq 1$.

\textit{Proof}.
Since $\Phi$ is a real quantum channel, its Kraus operators satisfy the normalization condition
\[
\sum_{k=1}^n K_k^\dagger K_k = \mathbf{I}_2.
\]
Taking the trace on both sides gives
\[
\sum_{k=1}^n \operatorname{tr}(K_k^\dagger K_k) = \operatorname{tr}(\mathbf{I}_2) = 2.
\]

For each real matrix $K_k$, its determinant reads
\[
\det(K_k) = q_{11}^{(k)}q_{22}^{(k)} - q_{12}^{(k)}q_{21}^{(k)},
\]
and thus
\[
\begin{aligned}
|\det(K_k)|
&\leq |q_{11}^{(k)}q_{22}^{(k)}| + |q_{12}^{(k)}q_{21}^{(k)}| \\
&\leq \frac{1}{2}\big[(q_{11}^{(k)})^2 + (q_{22}^{(k)})^2 + (q_{12}^{(k)})^2 + (q_{21}^{(k)})^2\big] \\
&= \frac{1}{2}\operatorname{tr}(K_k^\dagger K_k).
\end{aligned}
\]

Summing over all $k$ and applying the triangle inequality yields
\[
\sum_{k=1}^n |\det(K_k)| \leq \frac{1}{2}\sum_{k=1}^n \operatorname{tr}(K_k^\dagger K_k) = \frac{1}{2} \cdot 2 = 1,
\]
hence
\[
|H| = \left|\sum_{k=1}^n \det(K_k)\right| \leq \sum_{k=1}^n |\det(K_k)| \leq 1,
\]
which completes the proof.
$\hfill\qedsymbol$

\indent {\bf Lemma 2}
    For any real quantum channel \(\Phi(\cdot) = \sum_k K_k (\cdot) K_k^\dagger\), there exists a real constant
    \(c_\Phi = \sum_k \det(K_k) = -H\)
    such that for all qubit states \(\rho\),
    \[
        \operatorname{Im}(\Phi(\rho)) = c_\Phi \cdot \operatorname{Im}(\rho),
    \]
    where \(\operatorname{Im}(\rho) = (\rho - \rho^*) / 2\) denotes the imaginary part of the state \(\rho\).

\textit{Proof}.
Using the Bloch representation \(\rho = \frac{1}{2}(\mathbf{I}_2 + r_x \sigma_x + r_y \sigma_y + r_z \sigma_z)\) and \(\sigma_y^* = -\sigma_y\), \(\sigma_{x}^* = \sigma_{x}\), \(\sigma_{z}^* = \sigma_{z}\), we obtain
\[
\operatorname{Im}(\rho) = \frac{\rho - \rho^*}{2} = \frac{r_y}{2}\sigma_y.
\]
For a real channel, the \(y\)-component of the output Bloch vector satisfies \(r'_y = c_\Phi r_y\) with \(c_\Phi = \sum_k \det(K_k) = -H\). Therefore,
\[
\operatorname{Im}(\Phi(\rho)) = \frac{r'_y}{2}\sigma_y = c_\Phi \operatorname{Im}(\rho),
\]
which completes the proof.
$\hfill\qedsymbol$

Next, we derive the basic trace identities satisfied by direct sum states.

\indent {\bf Lemma 3}
    Let $\rho_1, \rho_2, \dots, \rho_n \in \mathcal{D}(\mathcal{H})$,
    $\alpha \in (0,1)$, and  $\{p_1, p_2, \dots, p_n\}$ be any probability
    distribution with $\rho = \bigoplus_{i=1}^n p_i \rho_i$, we have
\begin{equation}
  \operatorname{tr}\left( \rho^\alpha \left( \rho^* \right)^{1-\alpha} \right) = \sum_{i=1}^n p_i \operatorname{tr}\left( \rho_i^\alpha \left( \rho_i^* \right)^{1-\alpha} \right).
\end{equation}
\textit{Proof}. Direct calculations show that
    \begin{align*}
\operatorname{tr}\left(\rho^\alpha (\rho^*)^{1-\alpha}\right)
&= \operatorname{tr}\left( \left( \bigoplus_{i=1}^n p_i \rho_i \right)^\alpha \left( \bigoplus_{i=1}^n p_i \rho_i^* \right)^{1-\alpha} \right) \\
&= \operatorname{tr}\left( \left( \bigoplus_{i=1}^n p_i^\alpha \rho_i^\alpha \right) \left( \bigoplus_{i=1}^n p_i^{1-\alpha} (\rho_i^*)^{1-\alpha} \right) \right) \\
&= \operatorname{tr}\left( \bigoplus_{i=1}^n p_i^\alpha p_i^{1-\alpha} \rho_i^\alpha (\rho_i^*)^{1-\alpha} \right) \\
&= \sum_{i=1}^n p_i \operatorname{tr}\left( \rho_i^\alpha (\rho_i^*)^{1-\alpha} \right),
\end{align*}
which completes the proof.
$\hfill\qedsymbol$

The characterization of imaginarity freezing relies critically on the monotonicity and convexity of certain functions of the Bloch vector magnitude. We now introduce these auxiliary functions and prove their key analytic properties.

\indent Let $R\in(0,1]$, $\alpha\in(0,1)$, $a>0$, and $b\in[0,1)$. Define the auxiliary functions
\begin{equation}
C(R,\alpha)=(1-R)^\alpha(1+R)^{1-\alpha}+(1-R)^{1-\alpha}(1+R)^\alpha, \label{eq:C_def}
\end{equation}
\begin{equation}
f(R,\alpha)=\frac{1-\dfrac{1}{2}C(R,\alpha)}{R^2},
\end{equation}
and
\begin{equation}
Q(a,b)=-2\cosh a+(2\cosh^2a-\sinh^2a)\cosh(ba)-b\sinh a\cosh a\sinh(ba).
\end{equation}

\indent {\bf Lemma 4}
The auxiliary functions $C(R,\alpha)$, $f(R,\alpha)$, and $Q(a,b)$ defined above satisfy

\indent (1) For all $R\in(0,1]$ and $\alpha\in(0,1)$, the function
$C(R,\alpha)$ satisfies

\quad (i) $0<C(R,\alpha)<2$;

\quad (ii) $C(R,\alpha)$ is strictly decreasing with respect to
$R\in(0,1]$ for any fixed $\alpha\in (0,1)$;

\quad (iii) $C(R,\alpha)$ is strictly concave with respect to
$R\in(0,1]$ for any fixed $\alpha\in (0,1)$;

\indent (2) $Q(a,b)>0$ for each $a>0$ and $b\in[0,1)$;

\indent (3) $f(R,\alpha)$ is strictly increasing with respect to
$R\in(0,1]$ for any fixed $\alpha\in(0,1)$.

We leave the proof of Lemma 4 in Appendix A.

Building on the above function properties, we further introduce the following function that captures the core quantity inside \(M_{\alpha,\beta}^{H}(\rho)\), and derive its closed-form expression for arbitrary qubit states.

For any $R\in(0,1]$ and $\alpha\in(0,1)$, define
\begin{equation}\label{eq7tp}
    T(\rho)=\operatorname{tr}\left( \rho^\alpha (\rho^*)^{1-\alpha} \right).
\end{equation}
Through simple calculations,
for any qubit state $\rho$ with Bloch vector $\vec{r}$ with length $R=\|\vec{r}\|$, we have
\begin{equation}\label{eq8tp}
T(\rho) = 1 - \left( 1 - \frac{C(R,\alpha)}{2} \right) \frac{r_y^2}{R^2}.
\end{equation}
Using the explicit expression of \(T(\rho)\), we immediately obtain the necessary and sufficient condition for the imaginarity monotone \(M_{\alpha,\beta}^{H}(\rho)\) to be frozen under a real quantum channel.

We parameterize an arbitrary single-qubit state by its Bloch parameters
\(
\big(R,\; |r_y|\big),
\)
where $R = \sqrt{r_x^2 + r_y^2 + r_z^2}$ denotes the norm of the Bloch
vector $\vec{r}=(r_x,r_y,r_z)$, and $|r_y|$ is the
magnitude of its $y$-component.

\indent {\bf Proposition 1} Let $\rho$ be a qubit state with Bloch
parameters $(R,|r_y|)$, $\Phi$ be a real quantum channel and
$\Phi(\rho)$ with Bloch parameters $(R',|r'_y|)$. Then
$M_{\alpha,\beta}^{H}(\Phi(\rho))=M_{\alpha,\beta}^{H}(\rho)$ for
$\alpha \in (0,1)$, and $\beta\in(0,1]$ if and only if
\begin{equation}
    \left( 1 - \frac{C(R',\alpha)}{2} \right) \cdot \frac{{r'_y}^2}{R'^2} = \left( 1 - \frac{C(R,\alpha)}{2} \right) \cdot \frac{r_y^2}{R^2}.
\end{equation}
\textit{Proof}.
From Eq.~(\ref{Equation1}), $M_{\alpha,\beta}^{H}(\Phi(\rho))=M_{\alpha,\beta}^{H}(\rho)$ if and only if $T(\Phi(\rho))=T(\rho)$. Substituting the closed-form expression of $T(\rho)$ and rearranging terms yields the desired condition.
$\hfill\qedsymbol$

\indent {\bf Remark 1} The freezing condition in Proposition 1 is
independent of $\beta$. Since $M_{\alpha,\beta}^{H}(\rho)$ is a
strictly monotonic function of $T(\rho)$, $M_{\alpha,\beta}^{H}$
freezes if and only if $T$ freezes. As $T(\rho)$ does not depend on
$\beta$, the freezing criterion is the same for all choices of
$\beta$, unifying the freezing results for Rényi, Tsallis, and
other special cases of the unified $(\alpha,\beta)$-relative
entropy.

The preceding theorem gives the freezing condition for a given qubit state.
 We now show that if freezing holds for all qubit states,
 the real channel must necessarily be a real unitary channel.

\indent {\bf Theorem 1} Let $\rho \in \mathcal{D}(\mathcal{H})$ be a
qubit state, $\alpha \in (0,1)$, and $\beta\in(0,1]$, and $\Phi$ be
a real quantum channel. Then
\begin{equation}
    M_{\alpha,\beta}^{H}(\Phi(\rho)) = M_{\alpha,\beta}^{H}(\rho),
\end{equation}
if and only if $\Phi$ is a real unitary channel, i.e.,
\begin{equation}
    \Phi(\rho) = U\rho U^\dagger,
\end{equation}
where $U$ is an orthogonal matrix.

We leave the proof of Theorem 1 in Appendix B.\\

\noindent {\bf 4 Freezing imaginarity monotone \( M_{\alpha,\beta}^{H}(\rho)\) for $X$-states}\\\hspace*{\fill}\\
\indent In this section, we first present the general necessary
and sufficient condition for those quantum channels that map $X$-states to $X$-states, as well
as the equivalent block structure theorems for even
and odd dimensional cases.\\

\noindent {\bf 4.1 $X$-states \(\mathcal{X}\)}\\\hspace*{\fill}\\
\indent A state $\rho\in\mathcal{D}(\mathcal{H})$ is called an $X$-state if and only if for all $1\leq i,j\leq d$, the matrix element $\langle i|\rho|j\rangle=0$ whenever $j\neq i$ and $j\neq d+1-i$.
The set of all $X$-states is denoted by $\mathcal{X}$. Its matrix form reads
$$\rho = \begin{pmatrix}
\rho_{11} & 0 & \cdots & 0 & \rho_{1d} \\
0 & \rho_{22} & \cdots & \rho_{2,d-1} & 0 \\
\vdots & \vdots & \ddots & \vdots & \vdots \\
0 & \rho_{d-1,2} & \cdots & \rho_{d-1,d-1} & 0 \\
\rho_{d1} & 0 & \cdots & 0 & \rho_{dd}
\end{pmatrix},$$
that is, non-zero entries are only distributed on the main diagonal and the anti-diagonal.

For any $X$-state, there exists a corresponding permutation matrix \(P_{\eta(d)}\) that transforms \(P_{\eta(d)} \rho P_{\eta(d)}^\dagger\) into a block-diagonal form\cite{Bai2024PhysScr}.

First, consider the case of even dimension.
Let $d$ be an even integer. For an arbitrary $X$-state $\rho\in\mathcal{X}$,
there exists a permutation operator $P_{\eta(d)}$ associated with
the permutation $\eta(d)$, such that $\rho$ can be represented as the direct sum of $d/2$ quantum states
$$
P_{\eta(d)}\rho P_{\eta(d)}^{\dagger}=\rho_1\oplus\rho_2\oplus\cdots\oplus\rho_{\frac{d}{2}},
$$
where the state $\rho_i$ is defined as
$$
\rho_i=
\begin{pmatrix}
\rho_{ii}&\rho_{i,d+1-i}\\
\rho_{d+1-i,i}&\rho_{(d+1-i)(d+1-i)}
\end{pmatrix}.
$$
The permutation mapping $\eta(d)$ follows the rule
$$
\eta(d)(i)=2i-1,\quad \eta(d)(d+1-i)=2i,\quad i=1,2,\dots,\frac{d}{2}.
$$

We then consider the odd dimensional case.
Let $d$ be an odd integer, and $\left\lfloor   \right\rfloor$ denote the floor function. For any $X$-state $\rho\in\mathcal{X}$, the permutation operator $P_{\eta(d)}$ transforms $\rho$ into the direct sum of $\left\lfloor \frac{d}{2} \right\rfloor$ quantum states and an additional one-dimensional matrix
$$
P_{\eta(d)}\rho P_{\eta(d)}^{\dagger}=\rho_1\oplus\rho_2\oplus\cdots\oplus\rho_{\left\lfloor \frac{d}{2} \right\rfloor}\oplus\rho_{\left\lfloor \frac{d}{2} \right\rfloor+1},
$$
where the definition of $\rho_i$ is identical to those in the even-dimensional case,
the permutation mapping $\eta(d)$ satisfies
$$
\eta(d)(i)=2i-1,\ \eta(d)(d+1-i)=2i,\ \eta(d)\left(\left\lfloor \frac{d}{2} \right\rfloor+1\right)=d,\quad i=1,2,\dots,\left\lfloor \frac{d}{2} \right\rfloor.
$$
For greater clarity of the above argument, we now present an example.
For an $X$-state in a 5-dimensional Hilbert space, its general form is
$$
\rho = \begin{pmatrix}
\rho_{11} & 0 & 0 & 0 & \rho_{15} \\
0 & \rho_{22} & 0 & \rho_{24} & 0 \\
0 & 0 & \rho_{33} & 0 & 0 \\
0 & \rho_{42} & 0 & \rho_{44} & 0 \\
\rho_{51} & 0 & 0 & 0 & \rho_{55}
\end{pmatrix}.
$$

The corresponding permutation matrix is
$$
P_{\eta(d)} = \begin{pmatrix}
1 & 0 & 0 & 0 & 0 \\
0 & 0 & 1 & 0 & 0 \\
0 & 0 & 0 & 0 & 1 \\
0 & 0 & 0 & 1 & 0 \\
0 & 1 & 0 & 0 & 0
\end{pmatrix}.
$$

By a direct calculation, we obtain
$$
P_{\eta(d)} \rho P_{\eta(d)}^\dagger = \begin{pmatrix}
\rho_{11} & \rho_{15} & 0 & 0 & 0 \\
\rho_{51} & \rho_{55} & 0 & 0 & 0 \\
0 & 0 & \rho_{22} & \rho_{24} & 0 \\
0 & 0 & \rho_{42} & \rho_{44} & 0 \\
0 & 0 & 0 & 0 & \rho_{33}
\end{pmatrix}
= \begin{pmatrix} \rho_{11} & \rho_{15} \\ \rho_{51} & \rho_{55} \end{pmatrix} \oplus \begin{pmatrix} \rho_{22} & \rho_{24} \\ \rho_{42} & \rho_{44} \end{pmatrix} \oplus \rho_{33}.
$$

\noindent {\bf 4.2 $X$-State Preserving Quantum Channels}\\\hspace*{\fill}\\
\indent We first investigate the explicit form of those quantum
channels mapping $X$-states to $X$-states, laying the groundwork for
our subsequent analysis of freezing imaginarity.

Let \( G \) denote the set of block-diagonal density operators.
For any \( d \)-dimensional density operator \( \tau \in G \),
its block structure depends on the parity of \( d \): if \( d = 2t \),
then \( \tau = \bigoplus_{k=1}^{t} \tau_k \); if \( d = 2t+1 \),
then \( \tau = \left( \bigoplus_{k=1}^{t} \tau_k \right) \oplus a \mathbf{I_1} \),
where each \( \tau_k \) is a \( 2\times 2 \) block for \( k = 1,2,\dots,t \),
and \( a\in R \).

For any \( d \)-dimensional \( X \)-state \( \rho \in \mathcal{X} \),
we define the quantum operation \( \Gamma_d(\rho) = P_{\eta(d)} \rho P_{\eta(d)}^\dagger \),
where \( P_{\eta(d)} \) is the fixed permutation matrix for \( d \)-dimensional \( X \)-states
introduced above, which is manifestly invertible.
Since \( \operatorname{tr}\big(\Gamma_d(\rho)\big) = \operatorname{tr}(\rho) = 1 \), \( \Gamma_d \)
is an invertible quantum channel, and by construction \( \Gamma_d(\rho) \in G \) holds for
all \( \rho \in \mathcal{X} \).

For any \( d \)-dimensional block-diagonal density operator \( \tau \in G \),
we define the quantum channel
\[ \Phi(\tau) = \sum_{k=1}^{n} K_k \tau K_k^\dagger , \]
which satisfies the closure property \( \Phi(\tau) \in G \) for all \( \tau \in G \).

The quantum channel \( \tilde{\Phi} \) is defined as the composition
\( \Gamma^{-1} \circ \Phi \circ \Gamma \). For any \( \rho \in \mathcal{X} \),
$$
\begin{aligned}
\tilde{\Phi}(\rho)
&= \Gamma^{-1} \circ \Phi \circ \Gamma (\rho) \\
&= \sum_{k=1}^{n} P_{\eta(d)}^\dagger K_k P_{\eta(d)} \, \rho \, P_{\eta(d)}^\dagger K_k^\dagger P_{\eta(d)} \\
&= \sum_{k=1}^{n} \tilde{K}_k \, \rho \, \tilde{K}_k^\dagger,
\end{aligned}
$$
where
\begin{equation}\label{KKK1}
     \tilde{K}_k = P_{\eta(d)}^\dagger K_k P_{\eta(d)}
\end{equation}for each index \( k \).
Consequently, \( \tilde{\Phi}(\rho) \in \mathcal{X} \) holds for all \( \rho \in \mathcal{X} \).

Based on the above block-diagonal decomposition of $X$ states,
we can directly derive the structure of Kraus operators $\{K_k\}$ for the aforementioned maps \(\Phi\)
 by leveraging existing results from
the resource theory of block coherence.
In Ref. \cite{XSTP}, Dey et al. systematically characterized
 block incoherent operations (BIO),
which are defined as completely positive and
trace-preserving (CPTP) maps that transform any block-diagonal state
into a block-diagonal one, and proved the fundamental
structural theorem for this class of operations.

\indent {\bf Lemma 5}\cite{XSTP}
Let $\Phi$ be a completely positive trace preserving (CPTP) map on $ \mathcal{D}(\mathcal{H})$.
$\Phi$ is a BIO if and only if it can be represented by Kraus operators $\{K_j\}$ of the form
\begin{equation}
    K_j=\sum_i P_{f(i)}C_jP_i,
\end{equation}
where $f$ is some index function and \(\{P_i\}\) is a complete set of orthogonal projection
operators acting on \(\mathcal{H}\) that fix
the block structure,
 and $C_j$ is a complex matrix.

We illustrate the explicit form of the Kraus operators $K_j$ through a concrete example. Recall that for any $d$-dimensional $X$-state $\rho \in \mathcal{X}$, the permuted operator $P_{\eta(d)} \rho P_{\eta(d)}^\dagger$ is block diagonal, with each subblock of dimension $2 \times 2$ (and a single $1 \times 1$ block when $d$ is odd). The collection of index blocks is defined as

\[
A = \left\{\, \{2m-1,\, 2m\}\ \bigg|\ m = 1,2,\dots,\left\lfloor \frac{d}{2} \right\rfloor \,\right\}
\cup
\begin{cases}
\{\,d\,\}, & d \text{ odd}, \\[2pt]
\varnothing, & d \text{ even}.
\end{cases}.
\]

Consider the five-dimensional case with
\[
A = \big\{\{1,2\},\ \{3,4\},\ \{5\}\big\}.
\]
The corresponding block projectors are
\[
P_{\{1,2\}} = \mathbf{I}_2 \oplus O_3, \qquad
P_{\{3,4\}} = O_2 \oplus \mathbf{I}_2 \oplus O_1, \qquad
P_{\{5\}} = O_4 \oplus I_1,
\]
where $I_n$ and $O_n$ denote the $n \times n$ identity and zero matrices, respectively.

Let the index map $f : A \to A$ be specified by
\[
f(\{1,2\}) = \{3,4\}, \qquad
f(\{3,4\}) = \{3,4\}, \qquad
f(\{5\}) = \{1,2\}.
\]
The Kraus operator then takes the form

$$
K_j = \sum_{i \in A} P_{f(i)}\, C_j\, P_i^\dagger = \begin{pmatrix}
0 & 0 & 0 & 0 & K_{15} \\
0 & 0 & 0 & 0 & K_{25} \\
K_{31} & K_{32} & K_{33} & K_{34} & 0 \\
K_{41} & K_{42} & K_{43} & K_{44} & 0 \\
0 & 0 & 0 & 0 & 0
\end{pmatrix}.
$$

This example makes the structural feature of block incoherent operations transparent:
for every Kraus operator $K_k$ in the representation $\{K_k\}_{k=1}^{n}$ of a BIO map $\Phi$,
the columns are partitioned into blocks according to the index set $A$, and each column block
contains at most one nonzero row block.

By definition, the quantum channel $\tilde{\Phi}$ preserves $d$-dimensional $X$-states if and only if the
channel $\Phi$ preserves the corresponding block-diagonal density operators in $G$.
From Eq.~(\ref{KKK1}) we have
\begin{equation}
    \widetilde{K}_k = P_{\eta(d)}^\dagger K_k P_{\eta(d)}
    \quad\Longleftrightarrow\quad
    P_{\eta(d)} \widetilde{K}_k P_{\eta(d)}^\dagger = K_k,
\end{equation}
which implies that, upon conjugation by the permutation matrix $P_{\eta(d)}$,
every Kraus operator in the representation $\{\widetilde{K}_k\}_{k=1}^{n}$ of $\tilde{\Phi}$
acquires a block-partitioned form in which each column block contains at most one nonzero row block.

To elucidate how Kraus operators of this form are constructed, we first introduce a class of involutory permutations.

\indent {\bf Definition 1}
The reverse-order involutory permutation on the index set $[d]=\{1,2,\dots,d\}$ is defined as
$$\pi: [d]\to[d],\quad \pi(i)=d+1-i.$$
It is clear that $\pi$ satisfies the involutory property $\pi\circ\pi=\operatorname{id}$.

We partition $[d]$ into disjoint orbits under the action of $\pi$:

 (1) Paired orbit: If $i\neq\pi(i)$, the orbit is $O_i=\{i,\pi(i)\}$, corresponding to the 2-dimensional subspace $\mathcal{H}_i=\operatorname{Span}\{|i\rangle,|\pi(i)\rangle\}$ of $\mathcal{H}$;

 (2) Trivial orbit: When $d$ is odd, there exists a unique fixed point $c=(d+1)/2$ satisfying $\pi(c)=c$, corresponding to the trivial orbit $O_c=\{c\}$ and the 1-dimensional subspace $\mathcal{H}_c=\operatorname{Span}\{|c\rangle\}$.

 This gives the orthogonal direct-sum decomposition of $\mathcal{H}$,
$$\mathcal{H} = \bigoplus_{s\in S} \mathcal{H}_s,$$
where $S$ is the index set of orbits. For even $d=2t$, $|S|=t$. All subspaces are 2-dimensional; for odd $d=2t+1$, $|S|=t+1$, with $t$ 2-dimensional subspaces and one 1-dimensional subspace.

Under the orbit partition induced by the reverse-order involutory permutation \(\pi\) defined in Definition 1, each Kraus operator \(K_k\) of the quantum channel \(\Phi\) can be rearranged into a block matrix, with its subblocks having the corresponding dimensions.

We now present the explicit block structure of an arbitrary \(d\)-dimensional matrix \(K\), valid for both even and odd \(d\),
\[
K = \sum_{i,j=1}^{d} K_{i,j}\, |i\rangle\langle j|,
\]
where \(K_{i,j} = \langle i|K|j\rangle\) denotes the \((i,j)\)-th matrix element of \(K\) in the computational basis.

Specifically, the block partition of $K$ is constructed according to the following three rules:

(1) \textit{Row grouping}. For each paired orbit $O_r = \{r, \pi(r)\}$, the rows of $K$ indexed by $r$ and $\pi(r)$ form the $r$-th row group. For the unique trivial orbit $O_c = \{c\}$ (which exists only when $d$ is odd), the single row indexed by $c$ forms the $c$-th row group.

(2) \textit{Column grouping}. For each paired orbit $O_s = \{s, \pi(s)\}$, the columns of $K$ indexed by $s$ and $\pi(s)$ form the $s$-th column group. For the unique trivial orbit $O_c = \{c\}$, the single column indexed by $c$ forms the $c$-th column group.

(3) \textit{Subblock correspondence}. The subblock $K^{(r,s)}$ at the intersection of the $r$-th row group and the $s$-th column group is precisely the $2 \times 2$ matrix formed by the four entries of $K$ at positions \((r,s)\), $(r,\pi(s))$, $(\pi(r),s)$, and $(\pi(r),\pi(s))$, arranged in natural index order. When either $O_r$ or $O_s$ is a trivial orbit, the corresponding subblock reduces to a $1 \times 2$, $2 \times 1$, or $1 \times 1$ matrix accordingly.

We now illustrate the orbit partition through concrete examples.

For \(d=6\), the reverse-order permutation $\pi(i) = 7-i$ decomposes the index set into three disjoint paired orbits
\[
O_1 = \{1,6\}, \qquad O_2 = \{2,5\}, \qquad O_3 = \{3,4\}.
\]

Under this partition, the transformed matrix \(K\) can be written as a \(3\times3\) block matrix composed of \(2\times2\) subblocks, and its one-to-one correspondence with the original matrix elements \(K_{i,j} = \langle i|K|j\rangle\) can be explicitly expressed as
\[
K = \begin{pmatrix}
\underbrace{\begin{pmatrix} K_{11} & K_{16} \\ K_{61} & K_{66} \end{pmatrix}}_{K^{(1,1)}} &
\underbrace{\begin{pmatrix} K_{12} & K_{15} \\ K_{62} & K_{65} \end{pmatrix}}_{K^{(1,2)}} &
\underbrace{\begin{pmatrix} K_{13} & K_{14} \\ K_{63} & K_{64} \end{pmatrix}}_{K^{(1,3)}} \\[12pt]
\underbrace{\begin{pmatrix} K_{21} & K_{26} \\ K_{51} & K_{56} \end{pmatrix}}_{K^{(2,1)}} &
\underbrace{\begin{pmatrix} K_{22} & K_{25} \\ K_{52} & K_{55} \end{pmatrix}}_{K^{(2,2)}} &
\underbrace{\begin{pmatrix} K_{23} & K_{24} \\ K_{53} & K_{54} \end{pmatrix}}_{K^{(2,3)}} \\[12pt]
\underbrace{\begin{pmatrix} K_{31} & K_{36} \\ K_{41} & K_{46} \end{pmatrix}}_{K^{(3,1)}} &
\underbrace{\begin{pmatrix} K_{32} & K_{35} \\ K_{42} & K_{45} \end{pmatrix}}_{K^{(3,2)}} &
\underbrace{\begin{pmatrix} K_{33} & K_{34} \\ K_{43} & K_{44} \end{pmatrix}}_{K^{(3,3)}}
\end{pmatrix},
\]
where \(K^{(r,s)}\) denotes the subblock at the \(r\)-th row and \(s\)-th column after the block re-arrangement.

For \(d=5\), the reverse-order permutation $\pi(i) = 6-i$ decomposes the index set into two paired orbits and one unique trivial orbit (the fixed point of $\pi$)
\[
O_1 = \{1,5\}, \qquad O_2 = \{2,4\}, \qquad O_3 = \{3\}.
\]

Under this grouping, the transformed matrix $K$ can be written as a $3 \times 3$ block matrix with mixed subblock dimensions ($2 \times 2$, $2 \times 1$, $1 \times 2$, $1 \times 1$), with the one-to-one correspondence to the original matrix elements explicitly given by
\[
K = \begin{pmatrix}
\underbrace{\begin{pmatrix} K_{11} & K_{15} \\ K_{51} & K_{55} \end{pmatrix}}_{K^{(1,1)}} &
\underbrace{\begin{pmatrix} K_{12} & K_{14} \\ K_{52} & K_{54} \end{pmatrix}}_{K^{(1,2)}} &
\underbrace{\begin{pmatrix} K_{13} \\ K_{53} \end{pmatrix}}_{K^{(1,3)}} \\[12pt]
\underbrace{\begin{pmatrix} K_{21} & K_{25} \\ K_{41} & K_{45} \end{pmatrix}}_{K^{(2,1)}} &
\underbrace{\begin{pmatrix} K_{22} & K_{24} \\ K_{42} & K_{44} \end{pmatrix}}_{K^{(2,2)}} &
\underbrace{\begin{pmatrix} K_{23} \\ K_{43} \end{pmatrix}}_{K^{(2,3)}} \\[12pt]
\underbrace{\begin{pmatrix} K_{31} & K_{35} \end{pmatrix}}_{K^{(3,1)}} &
\underbrace{\begin{pmatrix} K_{32} & K_{34} \end{pmatrix}}_{K^{(3,2)}} &
\underbrace{K_{33}}_{K^{(3,3)}}
\end{pmatrix},
\]
where \(K^{(r,s)}\) denotes the subblock at the \(r\)-th row and \(s\)-th column after the block re-arrangement.

\indent We are now in a position to present the explicit form of the
Kraus operators for real quantum channels preserving $X$-states in
both even and odd-dimensional systems.

\indent {\bf Lemma 6}
Let $d=2t$ be even. A real quantum channel $\Phi$ preserves all $X$-states in $\mathcal{X}$ if and only if there exists a Kraus representation $\{K_k\}$ of $\Phi$, such that the permuted Kraus operators are
$$P_{\eta(d)}K_kP_{\eta(d)}^{\dagger} = \begin{pmatrix}
K_k^{(1,1)} & K_k^{(1,2)} & \cdots & K_k^{(1,t)} \\
K_k^{(2,1)} & K_k^{(2,2)} & \cdots & K_k^{(2,t)} \\
\vdots & \vdots & \ddots & \vdots \\
K_k^{(t,1)} & K_k^{(t,2)} & \cdots & K_k^{(t,t)}
\end{pmatrix},$$
where $K_k^{(r,s)}$ is a $2\times2$ real matrix; for every $k=1,2,\dots,n$, each column contains at most one nonzero subblock $K_k^{(r,s)}$.

\textit{Proof}.
The sufficiency is immediate.
It remains to prove the necessity.
 Let $d=2t$
be even and suppose that the real channel
 $\Phi$ preserves all $X$-states
  in $\mathcal{X}$. By the block structure
  induced by the reverse-order involution
   $\pi$,
   the index set $[d]$ decomposes into paired
    orbits, with orbit index set $S$ and
     $|S|=t$. Applying the representation in
      Lemma~5 to each Kraus
      operator $K_k$ of $\Phi$, the permuted
       Kraus operator takes the projection form
\[
P_{\eta(d)}\widetilde{K}_k P_{\eta(d)}^\dagger
= \sum_{i\in S} P_{f_k(i)}\, C_j^{(k)}\, P_i^\dagger,
\]
where $f_k:S\to S\cup\{\varnothing\}$ is an index function and $C_j^{(k)}=\sum_{l,m=1}^{d}K_{l,m}^{(k)}|l\rangle\langle m|$ is an arbitrary matrix. After partitioning according to the orbit decomposition, each term $P_{f_k(i)} C_j^{(k)} P_i^\dagger$ is supported only on the $i$-th column block and the $f_k(i)$-th row block: the right projector $P_i$ selects the $i$-th orbit block as input, the left projector $P_{f_k(i)}$ selects the $f_k(i)$-th orbit block as output, and projectors onto distinct orbit blocks are mutually orthogonal. Hence a nonzero subblock occurs only at the position $(f_k(i),i)$ for $i\in S$. Thus the $i$-th column contains at most one nonzero row block, indexed by $f_k(i)$; if the $i$-th column vanishes identically, then $f_k(i)=\varnothing$. This proves the necessity.
$\hfill\qedsymbol$

\indent {\bf Lemma 7}
Let $d=2t+1$ be odd. For a real quantum channel $\Phi$, it preserves all $X$-states in $\mathcal{X}$ if and only if there exists a Kraus representation $\{K_k\}$ of $\Phi$ such that the Kraus operator in block matrix form
$$P_{\eta(d)}K_kP_{\eta(d)}^{\dagger} = \begin{pmatrix}
K_k^{(1,1)} & \cdots & K_k^{(1,t)} & K_k^{(1,c)} \\
\vdots & \ddots & \vdots & \vdots \\
K_k^{(t,1)} & \cdots & K_k^{(t,t)} & K_k^{(t,c)} \\
K_k^{(c,1)} & \cdots & K_k^{(c,t)} & K_k^{(c,c)}
\end{pmatrix},$$
where $K_k^{(c,c)}\in\mathbb{R}$ and $c=\frac{d+1}{2}$, $K_k^{(r,s)}$ is a $2\times2$ real matrix, $K_k^{(r,c)}$ is a $2\times1$ real matrix, $K_k^{(c,s)}$ is a $1\times2$ real matrix; for every $k=1,2,\dots,n$, each column contains at most one nonzero subblock $K_k^{(r,s)}$.

\textit{Proof}. The sufficiency is immediate. For the necessity, the
arguments are similar to the proof of Lemma~6, except that the orbit
index set $S$ now consists of $t$ paired orbits together with the
unique trivial orbit $\{c\}$, $c=\frac{d+1}{2}$, and hence
$|S|=t+1$. The projector onto this trivial orbit yields the
$1\times1$ central block $K_k^{(c,c)}$, while the blocks
intersecting it are of size $2\times1$ and $1\times2$. The same
orthogonality of the block projectors implies that each column
contains at most one nonzero subblock. This proves the necessity.
$\hfill\qedsymbol$\\

\noindent {\bf 4.3 Freezing imaginarity monotone \( M_{\alpha,\beta}^{H}(\rho)\) for specific classes of $X$-states}\\\hspace*{\fill}\\
\indent We are now ready to investigate the freezing condition of
imaginarity for $X$-states. We will consider the case of block-pure
$X$-states on even and odd-dimensional spaces, respectively.

Let $d=2t$ be a positive even integer. We denote by $\Omega_{X,E}$ the family of block-pure even-dimensional $X$-states $\rho = (\rho_{ij})_{d\times d} \in \mathcal{D}(\mathcal{H})$ such that
\[
P_{\eta(d)} \rho P_{\eta(d)}^\dagger = \dfrac{2}{d}\cdot\bigoplus_{s=1}^{d/2}  \widetilde{\rho}_s,
\]
where each $2\times 2$ subblock $\widetilde{\rho}_s$ takes the form
\[
\widetilde{\rho}_s = \frac{1}{2}\begin{pmatrix}
1 - z_s & x_s + \mathrm{i} y_s \\
x_s - \mathrm{i} y_s & 1 + z_s
\end{pmatrix},
\]
with real parameters $x_s, y_s, z_s \in \mathbb{R}$ satisfying
\[
x_s^2 + y_s^2 + z_s^2 = 1, \quad y_s \neq 0, \quad \forall s=1,2,\dots,\frac{d}{2}.
\]

For this family of block-pure even-dimensional $X$-states, the
following theorem gives a complete characterization of real channels
that simultaneously preserve $X$-states and freeze the imaginarity
monotone.

\indent {\bf Theorem 2} Let \(d=2t\) be an even integer, and let
\(\Phi\) be a real quantum channel such that \(\Phi(\rho) \in
\mathcal{X}\) for all \(\rho \in \mathcal{X}\). Then for any
\(\alpha \in (0,1)\), \(\beta \in (0,1]\) and \(\rho \in
\Omega_{X,E}\), \(\Phi\) satisfies \(
M_{\alpha,\beta}^{H}(\Phi(\rho)) = M_{\alpha,\beta}^{H}(\rho) \) if
and only if \(\Phi\) is a real unitary operation, i.e., \(\Phi(\rho)
= U\rho U^\dagger\), where \(U\) is a real orthogonal matrix such
that $P_{\eta(d)} U P_{\eta(d)}^\dagger$ is a block permutation
matrix with exactly one non-zero \(2\times2\) real orthogonal block
in each row and each column.

We leave the proof of Theorem 2 in Appendix C.

We next consider the case of odd-dimensional systems. Let $d=2t+1$
be a positive odd integer. We denote by $\Omega_{X,O}$ the family of
block-pure odd-dimensional $X$-states $\rho = (\rho_{ij})_{d\times
d} \in \mathcal{D}(\mathcal{H})$ such that
\[
P_{\eta(d)} \rho P_{\eta(d)}^\dagger = \left( \frac{2}{d}\bigoplus_{s=1}^{t} \widetilde{\rho}_s \right) \oplus \frac{1}{d} \cdot \mathbf{I_1},
\]
where \(\mathbf{I_1}\) denotes the \(1 \times 1 \) identity and each $2\times 2$ subblock $\widetilde{\rho}_s$ takes the form
\[
\widetilde{\rho}_s = \frac{1}{2}\begin{pmatrix}
1 - z_s & x_s + \mathrm{i} y_s \\
x_s - \mathrm{i} y_s & 1 + z_s
\end{pmatrix},
\]
with real parameters $x_s, y_s, z_s \in \mathbb{R}$ satisfying
\[
x_s^2 + y_s^2 + z_s^2 = 1, \quad y_s \neq 0, \quad \forall s=1,2,\dots,t.
\]

With the block-pure odd-dimensional state family in place, we now
give the corresponding freezing theorem for block-pure
odd-dimensional $X$-states as follows.

\indent {\bf Theorem 3} Let \(d=2t+1\) be an odd integer, and let
\(\Phi\) be a real quantum channel such that \(\Phi(\rho) \in
\mathcal{X}\) for all \(\rho \in \mathcal{X}\). Then for any
\(\alpha \in (0,1)\), \(\beta \in (0,1]\) and \(\rho \in
\Omega_{X,O}\), \(\Phi\) satisfies \(
M_{\alpha,\beta}^{H}(\Phi(\rho)) = M_{\alpha,\beta}^{H}(\rho) \) if
and only if \(\Phi\) is a real unitary operation, i.e., \(\Phi(\rho)
= U\rho U^\dagger\), where \(U\) is a real orthogonal matrix such
that $P_{\eta(d)} U P_{\eta(d)}^\dagger$ is the direct sum of a
block permutation matrix, containing exactly one non-zero
\(2\times2\) real orthogonal block in each row and each column and a
one-dimensional identity block.

The proof is similar to that of Theorem 2, and thus we omit it here.\\

\noindent {\bf 5 An Example}\\\hspace*{\fill}\\
\indent We now present a concrete example to illustrate Theorem~2.

\indent {\bf Example 1}
For $d=4$ ($t=2$) the freezing
unitary $U$ has exactly two block forms, which we examine separately. In both
cases the essence is the same: all per-block imaginarity magnitudes
$|y_1|,|y_2|$ are preserved and each block remains pure.

Consider the $X$-state
\[
\rho=\begin{pmatrix}
\frac{1}{4}\!\left(1-\frac{1}{\sqrt2}\right) & 0 & 0 & \dfrac{\text{i}}{4\sqrt2}\\[2pt]
0 & \dfrac18 & \dfrac{\text{i}\sqrt3}{8} & 0\\[2pt]
0 & -\dfrac{\text{i}\sqrt3}{8} & \dfrac38 & 0\\[2pt]
-\dfrac{\text{i}}{4\sqrt2} & 0 & 0 & \frac{1}{4}\!\left(1+\frac{1}{\sqrt2}\right)
\end{pmatrix}\in\Omega_{X,E},
\]
with $P_{\eta(4)}\rho P_{\eta(4)}^{\dagger}=\frac12(\tilde\rho_1\oplus\tilde\rho_2)$,
where the subblocks $\tilde\rho_1$ and $\tilde\rho_2$ are pure, with Bloch
vectors $\tilde r_1$ for $\tilde\rho_1$ and $\tilde r_2$ for $\tilde\rho_2$
given by
\[
\tilde r_1=\Bigl(0,\tfrac1{\sqrt2},\tfrac1{\sqrt2}\Bigr),\qquad
\tilde r_2=\Bigl(0,\tfrac{\sqrt3}{2},\tfrac12\Bigr).
\]
For pure subblocks $T(\tilde\rho_s)=1-y_s^2$ (Eq.~(\ref{eq8tp}) with
$R=1$), by Lemma 3, we have
\[
T(\rho)=\tfrac12(1-\tfrac12)+\tfrac12(1-\tfrac34)=\tfrac38.
\]

Let $U_1,U_2$ be arbitrary $2\times2$ real orthogonal matrices, written explicitly as
\[
U_r=R(\theta_r)=\begin{pmatrix}\cos\theta_r&-\sin\theta_r\\\sin\theta_r&\cos\theta_r\end{pmatrix}
\quad\text{or}\quad
U_r=S(\theta_r)=\begin{pmatrix}\cos\theta_r&\sin\theta_r\\\sin\theta_r&-\cos\theta_r\end{pmatrix},
\]
with $\varepsilon_r=\det U_r=\pm1$.

\smallskip\noindent

(i) Diagonal form: $P_{\eta(4)}UP_{\eta(4)}^{\dagger}=U_1\oplus
U_2$, $\tilde\sigma_1=U_1\tilde\rho_1U_1^{\dagger}$,
$\tilde\sigma_2=U_2\tilde\rho_2U_2^{\dagger}$. In this case, we have
\[
\tilde r_1'=\Bigl(-\tfrac{\sin2\theta_1}{\sqrt2},\tfrac{\varepsilon_1}{\sqrt2},\tfrac{\cos2\theta_1}{\sqrt2}\Bigr),\quad
\tilde r_2'=\Bigl(-\tfrac{\sin2\theta_2}{2},\tfrac{\varepsilon_2\sqrt3}{2},\tfrac{\cos2\theta_2}{2}\Bigr).
\]

\smallskip\noindent

(ii) Anti-diagonal form:
$P_{\eta(4)}UP_{\eta(4)}^{\dagger}=\begin{pmatrix}0&U_1\\U_2&0\end{pmatrix}$,
$\tilde\sigma_1=U_1\tilde\rho_2U_1^{\dagger}$,
$\tilde\sigma_2=U_2\tilde\rho_1U_2^{\dagger}$. In this case, we have
\[
\tilde r_1'=\Bigl(-\tfrac{\sin2\theta_1}{2},\tfrac{\varepsilon_1\sqrt3}{2},\tfrac{\cos2\theta_1}{2}\Bigr),\quad
\tilde r_2'=\Bigl(-\tfrac{\sin2\theta_2}{\sqrt2},\tfrac{\varepsilon_2}{\sqrt2},\tfrac{\cos2\theta_2}{\sqrt2}\Bigr).
\]

By Lemma 5 and Eq.~(\ref{eq8tp}), the imaginarity of the output state is
\[
T(\sigma)=\tfrac12\bigl(1-(y_1')^2\bigr)+\tfrac12\bigl(1-(y_2')^2\bigr)
=\tfrac12\Bigl(1-\tfrac12\Bigr)+\tfrac12\Bigl(1-\tfrac34\Bigr)=\tfrac38=T(\rho),
\]
where in form (ii) the two terms are merely exchanged.

In both cases the subblocks remain pure and the absolute values of their
$y$-components are unchanged,
\[
\{|y_1'|,|y_2'|\}=\{\tfrac1{\sqrt2},\tfrac{\sqrt3}{2}\}=\{|y_1|,|y_2|\},
\]
i.e. $|y_1'|=|y_1|$ and $|y_2'|=|y_2|$, where in form (ii) the two values
are merely exchanged between the subblocks. Hence
$M_{\alpha,\beta}^{H}(\sigma)=M_{\alpha,\beta}^{H}(\rho)$ for all
$\alpha,\beta$. \\

\noindent {\bf 6 Conclusions}\\\hspace*{\fill}\\
\indent In this work, we systematically investigated the freezing
behavior of the unified $(\alpha,\beta)$-relative entropy induced
imaginarity monotone under real quantum channels. For qubit systems,
we derived the closed-form expression of the monotone via the Bloch
vector representation and establish the necessary and sufficient
condition for its freezing under arbitrary real channels. We proved
that a real channel preserving the imaginarity monotone for all
qubit states must be a real unitary operation, and the freezing
condition is independent of $\beta$. For high-dimensional systems,
by focusing on a special class of $X$-states, we characterized the
block structure of real channels that preserve the $X$-structure,
and derived the necessary and sufficient conditions for imaginarity
freezing under such channels. It is found that the freezing channels
take the form of block-permutation real unitary ones. An example is
provided to verify the derived freezing criterion. Experimentally,
the freezing criterion can be verified in linear optical and NMR
platforms \cite{Chakrabarty2026}. In future work, it is worth
studying how to design optical experiments to verify our results and
explore the application of this monotone in monitoring decoherence.
It is also interesting to extend the freezing analysis to
multipartite imaginarity and investigate its relation to other
resource freezing phenomena.

\renewcommand{\theequation}{\Alph{section}\arabic{equation}}
\setcounter{equation}{0}

\begin{center}
\textbf{Appendix A. Proof of Lemma 4}
\end{center}
\renewcommand{\theequation}{A\arabic{equation}}
\setcounter{equation}{0}
\indent\indent By the definition of $C(R,\alpha)$, item (1) can be easily deduced. Now we concentrate on proving item (2).

Fix any fixed $a_0>0$ and regard $Q(a_0,b)$ as a one-variable
function in $b\in[0,1]$, which is continuously differentiable on
$[0,1]$. Note that $Q(a_0,0)>0$ and $Q(a_0,1)=0$.

Suppose that there exists $b_0\in[0,1)$ with $Q(a_0,b_0)\le0$.
The minimum of $Q(a_0,b)$ on $b_0\in(0,1)$ must be attained at an interior point.
Hence there exists a critical point $b_1\in(0,1)$ satisfying
\begin{equation*}
Q_b(a_0,b_1)=0,\qquad Q(a_0,b_1)=\min_{b\in[0,1]}Q(a_0,b)\le0.
\end{equation*}

Differentiating $Q(a_0,b)$ with respect to $b$, we get
\begin{equation*}
Q_b(a_0,b)=a_0(2\cosh^2a_0-\sinh^2a_0)\sinh(ba_0)
-\sinh a_0\cosh a_0\big[\sinh(ba_0)+ba_0\cosh(ba_0)\big].
\end{equation*}
Let $x=b_1a_0\in(0,a_0)$, so $b_1=x/a_0$. From $Q_b(a_0,b_1)=0$, we have
\begin{equation}\label{eqQA1}
a_0(2\cosh^2a_0-\sinh^2a_0)
=\frac{\sinh a_0\cosh a_0(\sinh x+x\cosh x)}{\sinh x}.
\end{equation}
It follows from $Q(a_0,b_1)\le0$ and $a_0\cdot Q(a_0,b_1)\le0$ that
\begin{equation}\label{eqQA2}
-2a_0\cosh a_0+a_0(2\cosh^2a_0-\sinh^2a_0)\cosh x
-x\sinh a_0\cosh a_0\sinh x\le0.
\end{equation}
Substituting Eq.~(\ref{eqQA1}) into Eq.~(\ref{eqQA2}) yields
\begin{equation}\label{eqQA3}
\frac{x}{\sinh x}+\cosh x\le\frac{2a_0}{\sinh a_0}.
\end{equation}

Define
\begin{equation*}
h(x)=\frac{x}{\sinh x}+\cosh x,\qquad x>0.
\end{equation*}
Then Eq.~(\ref{eqQA3}) becomes
\begin{equation*}
h(x)\le\frac{2a_0}{\sinh a_0}.
\end{equation*}
Note that
\begin{equation*}
h'(x)=\frac{\sinh x-x\cosh x}{\sinh^2x}+\sinh x
=\frac{\sinh^3x+\sinh x-x\cosh x}{\sinh^2x}.
\end{equation*}
Let $M(x)=\sinh^3x+\sinh x-x\cosh x$. Then
\begin{equation*}
M'(x)=3\sinh^2x\cosh x-x\sinh x
=\sinh x\left(\frac32\sinh 2x-x\right).
\end{equation*}
For $x>0$, $\sinh 2x>2x$, so $\frac32\sinh 2x-x>2x>0$; and $\sinh
x>0$, so $M'(x)>0$, i.e. $M$ is strictly increasing. As
$\lim_{x\to0^+}M(x)=0$, it follows that $M(x)>0$ for $x>0$, hence
$h'(x)>0$ and $h$ is strictly increasing. Since
$\lim_{x\to0^+}h(x)=2$, we obtain
\begin{equation*}
h(x)>2>\frac{2a_0}{\sinh a_0},
\end{equation*}
for $a_0>0$,
which contradicts Eq.~(\ref{eqQA3}). Therefore $Q(a,b)>0$ for all $a>0$, $b\in[0,1)$.

\smallskip
Next we prove item (3). Fix $\alpha\in(0,1)$ and write
$k=1-2\alpha$.

Let $u=\operatorname{arctanh}R$, $u>0$. Then
\begin{equation*}
R=\tanh u=\frac{e^u-e^{-u}}{e^u+e^{-u}},
\end{equation*}
and hence
\begin{equation*}
1-R=\frac{e^{-u}}{\cosh u},\qquad 1+R=\frac{e^u}{\cosh u}.
\end{equation*}
which yields that
\begin{equation*}
(1-R)^\alpha(1+R)^{1-\alpha}=\frac{e^{u(1-2\alpha)}}{\cosh u},\qquad
(1-R)^{1-\alpha}(1+R)^\alpha=\frac{e^{-u(1-2\alpha)}}{\cosh u}.
\end{equation*}
Thus
\begin{equation*}
C(u,\alpha)=\frac{e^{ku}+e^{-ku}}{\cosh u}=\frac{2\cosh(ku)}{\cosh u}.
\end{equation*}
Since $\alpha\in(0,1)$, we have $k\in(-1,1)$. Noting that $\cosh(ku)=\cosh(-ku)$,
$f$ is even with respect to $k$, so it suffices to consider $k\in[0,1)$.

Substituting $C(u,\alpha)$ into $f(u,\alpha)$, we get
\begin{equation*}
f(u,k)=\frac{1-\dfrac{\cosh(ku)}{\cosh u}}{\tanh^2u}
=\frac{\cosh^2u-\cosh u\cosh(ku)}{\sinh^2u}.
\end{equation*}
A direct differentiation gives $f'(u,k)=\frac{P(u)}{\sinh^4u}$,
where
\begin{equation*}
\begin{aligned}
P(u)&=\big[\sinh 2u-\sinh u\cosh(ku)-k\cosh u\sinh(ku)\big]\sinh^2u\\
&\quad-\big[\cosh^2u-\cosh u\cosh(ku)\big]\sinh 2u\\
&=\sinh u\,Q(u,k).
\end{aligned}
\end{equation*}
By item (2), for any fixed $k\in[0,1)$, $Q(u,k)>0$, and $\sinh u>0$ for $u>0$, so $P(u)>0$.
Consequently,
\begin{equation*}
f'(u,k)=\frac{P(u)}{\sinh^4u}>0.
\end{equation*}

Thus, for any fixed $k\in[0,1)$, $f(u,k)$ is strictly increasing for $u>0$. The substitution
$u=\operatorname{arctanh}R$ is strictly increasing on $R\in(0,1)$;
it follows that $f(R,\alpha)$ is
strictly increasing with respect to $R\in(0,1]$ for $\alpha\in(0,\frac12]$.
Since $f$ is even in $k$, the conclusion holds for all $\alpha\in(0,1)$.
$\hfill\qedsymbol$

\begin{center}
\textbf{Appendix B. Proof of Theorem 1}
\end{center}
\renewcommand{\theequation}{B\arabic{equation}}
\setcounter{equation}{0} \indent\indent   The sufficiency is
trivial. We now prove the necessity by proceeding in two steps.

\textbf{Step 1.} For any pure qubit state $\rho \in
\mathcal{D}(\mathcal{H})$, we have $R=\|\vec{r}\| = 1$, and the real
quantum channel $\Phi$ satisfies $\sum_{k=1}^n K_k^\dagger K_k =
\mathbf{I}_2$.

Since $M_{\alpha,\beta}^{H}(\Phi(\rho)) = M_{\alpha,\beta}^{H}(\rho)$, it follows from Theorem 1 that
\begin{equation*}
    \left( 1 - \frac{C(R',\alpha)}{2} \right) \cdot \frac{{r'_y}^2}{R'^2} =  r_y^2.
\end{equation*}
From Lemma 2, we have $r'_y = -H r_y$, where $H = \sum_{n=1}^m \left( q_{12}^{(n)} q_{21}^{(n)} - q_{11}^{(n)} q_{22}^{(n)} \right)$ is a constant independent of the input state. Substituting this into the above equation yields
\begin{equation}\label{Equation3}
    \left( 1 - \frac{C(R',\alpha)}{2} \right) \cdot \frac{H^2 r_y^2}{R'^2} =  r_y^2.
\end{equation}

For $r_y \neq 0$, we obtain
\begin{equation}\label{Equation4}
    \left( 1 - \frac{C(R',\alpha)}{2} \right) \cdot \frac{H^2}{R'^2} = 1.
\end{equation}

Equation (\ref{Equation4}) holds for all pure input states with $r_y \neq 0$. Note that the right-hand side is a constant independent of the input state. We can dynamically adjust $r_x$ and $r_z$ while keeping $r_y$ fixed and $R = \sqrt{r_x^2 + r_y^2 + r_z^2} = 1$. This changes the input state while keeping $r_y$ constant.

From Lemma 4, the left-hand side of (\ref{Equation4}) is a strictly increasing function of $R'$. For this expression to remain constant for all input states, $R'$ must itself be a constant.

Since $\Phi$ is a real channel, we have $R' \leq 1$ for all input states.
Therefore, the constant value of $R'$ must be 1. This gives \(H^2 = 1\),
and the equality in Eq. \eqref{Equation4} holds identically after substitution.
This means that $\Phi$ maps all pure qubit states to pure qubit states.

\textbf{Step 2.} Take an arbitrary mixed state $\sigma \in \mathcal{D}(\mathcal{H})$.
By Theorem 1, if
\begin{equation*}
    M_{\alpha,\beta}^{H}(\Phi(\sigma)) = M_{\alpha,\beta}^{H}(\sigma),
\end{equation*}
then
\begin{equation*}
    \left(1 - \frac{C(\widetilde{R}',\alpha)}{2}\right) \frac{(\widetilde{r}_y')^2}{(\widetilde{R}')^2}
    = \left(1 - \frac{C(\widetilde{R},\alpha)}{2}\right) \frac{\widetilde{r}_y^2}{\widetilde{R}^2}.
\end{equation*}

Here, $\vec{\widetilde{r}} = (\widetilde{r}_x, \widetilde{r}_y, \widetilde{r}_z)$
denotes the Bloch vector of $\sigma$, with $\widetilde{R} = \|\vec{\widetilde{r}}\|$
being its magnitude. Correspondingly,
let $\vec{\widetilde{r}'} = (\widetilde{r}_x', \widetilde{r}_y', \widetilde{r}_z')$
be the Bloch vector of $\Phi(\sigma)$, and $\widetilde{R}' = \|\vec{\widetilde{r}'}\|$.

Equivalently,
\begin{equation*}
f(\widetilde{R}',\alpha) H^2 = f(\widetilde{R},\alpha).
\end{equation*}

Since \(\Phi\) is required to satisfy the freezing condition for all quantum states,
it must in particular hold for all pure states. which immediately yields
, that $H^2 = 1$. Substituting it into the above equation gives
\begin{equation*}
f(\widetilde{R}',\alpha) = f(\widetilde{R},\alpha).
\end{equation*}

By Lemma 4, $f(R,\alpha)$ is strictly increasing with respect to $R$. It follows that the above equation holds if and only if $\widetilde{R}' = \widetilde{R}$.

From the above arguments, we claim that $\Phi$ is a unitary channel
\begin{equation*}
    \Phi(\rho) = U\rho U^\dagger,
\end{equation*}
where $U$ is an orthogonal matrix.
$\hfill\qedsymbol$

\begin{center}
\textbf{Appendix C. Proof of Theorem 2}
\end{center}
\renewcommand{\theequation}{C\arabic{equation}}
\setcounter{equation}{0}
\indent\indent The proof of sufficiency is straightforward. We now present the proof of necessity.

Let $\Phi(\rho) = \sigma$, $\widetilde{\rho}=P_{\eta(d)} \rho P_{\eta(d)}^\dagger$ and
$\widetilde{\sigma}=P_{\eta(d)} \sigma P_{\eta(d)}^\dagger$ and
 $\widetilde{\Phi}$ be the real quantum channel with Kraus
operators $P_{\eta(d)} K_k P_{\eta(d)}^\dagger$.
Then we have $\widetilde{\Phi}(\widetilde{\rho}) = \widetilde{\sigma}$
and $M_{\alpha,\beta}^{H}(\widetilde{\rho}) = M_{\alpha,\beta}^{H}(\widetilde{\sigma}).$

For any $\rho \in \Omega_{X,E}$, it holds that
\begin{equation*}
    \widetilde{\rho}=P_{\eta(d)} \rho P_{\eta(d)}^\dagger = \frac{2}{d} \bigoplus_{s=1}^t \widetilde{\rho}_s,
\end{equation*}
where each $\widetilde{\rho}_s$ is a pure qubit state with
$\operatorname{Im}(\widetilde{\rho}_s) \neq 0$, i.e., $y_s \neq 0$.
For $d=2$, the conclusion holds by Theorem 1. Next we discuss the
case $d>2$.

According to Lemma 5 and $T(\widetilde{\rho}_s) = 1 - y_s^2$, we have
\begin{equation*}
    T(\rho) = \sum_{s=1}^t \frac{2}{d} T(\widetilde{\rho}_s) = 1 - \frac{2}{d} \sum_{s=1}^t y_s^2.
\end{equation*}

The output $\Phi(\rho)=\sigma$ is an $X$-state. By Lemma 6, if $\Phi$ preserves $X$-states, then $\widetilde{\Phi}$ admits a Kraus representation $\widetilde{K}_k$ such that for each Kraus operator $\widetilde{K}_k$, its block structure satisfies
\begin{equation*}
    \widetilde{K}_k^{(r,s)} = 0 \quad \text{when} \quad r \neq r_{k,s},
\end{equation*}
which implies that the $s$-th input block can only be mapped to the unique $r_{k,s}$-th output block.

We now define the following real operations
\begin{equation*}
    \Phi_{r,s}(X) = \sum_{k: r_{k,s}=r} \widetilde{K}_k^{(r,s)} X (\widetilde{K}_k^{(r,s)})^T.
\end{equation*}
Then
\begin{equation*}
    \widetilde{\sigma}=P_{\eta(d)} \Phi(\rho) P_{\eta(d)}^\dagger = \frac{2}{d}\bigoplus_{r=1}^t \widetilde{\sigma}_r,
\end{equation*}
where
\begin{equation*}
    \widetilde{\sigma}_r =  \sum_{s=1}^t \Phi_{r,s}(\widetilde{\rho}_s).
\end{equation*}
By the trace-preserving property of $\Phi$, for each input block $s$, $\sum_{r=1}^t \Phi_{r,s}$ is also trace-preserving.

According to Lemma 6, for each $\Phi_{r,s}$, there exists a constant $c_{r,s} \in \mathbb{R}$ such that for all qubit states $\widetilde{\rho}_s$,
\begin{equation*}
    \operatorname{Im}(\Phi_{r,s}(\widetilde{\rho}_s)) = c_{r,s} \cdot \operatorname{Im}(\widetilde{\rho}_s).
\end{equation*}

By trace preservation, $\sum_{r=1}^t \operatorname{tr}(\widetilde{\sigma}_r) = \frac{d}{2}.$
Applying the additivity property of Lemma~5 again, we have
\begin{equation*}
    T(\Phi(\rho)) = \frac{2}{d}\sum_{r=1}^t \operatorname{tr}(\widetilde{\sigma}_r) T\left(\frac{\widetilde{\sigma}_r}{\operatorname{tr}(\widetilde{\sigma}_r)}\right).
\end{equation*}
Using the freezing condition $T(\Phi(\rho)) = T(\rho)$ and combining with the above decomposition, we obtain
\begin{equation}\label{Equation11}
\frac{2}{d}\sum_{r=1}^t \operatorname{tr}(\widetilde{\sigma}_r) T\left(\frac{\widetilde{\sigma}_r}{\operatorname{tr}(\widetilde{\sigma}_r)}\right) = 1 - \frac{2}{d} \sum_{s=1}^t y_s^2.
\end{equation}

States in $\Omega_{X,E}$ allow us to independently adjust the $x_s$ and $z_s$ components of each
$\widetilde{\rho}_s$ (as long as $x_s^2 + y_s^2 + z_s^2 = 1$) without changing
the value of $y_s$. In this case, the imaginary part of $\widetilde{\sigma}_r$,
given by $y'_r = \sum_{s=1}^t c_{r,s} y_s$, remains unchanged due to
the linearity of the imaginary part channel. Meanwhile, the real
parts of $\widetilde{\sigma}_r$, namely $x_r'$ and $z_r'$, vary linearly with $x_s$
and $z_s$, which consequently causes the length of the Bloch vector
of $\widetilde{\sigma}_r$, defined as $R_r = \sqrt{(x_r')^2 + (y_r')^2 + (z_r')^2}$,
to change as well.

Substituting the explicit expression for the imaginarity monotone of qubit states into Eq.~\eqref{Equation11}, we get
\begin{equation*}
    1 - \frac{2}{d}\sum_{r=1}^t \frac{\operatorname{tr}(\widetilde{\sigma}_r)}{R_r^2} \left(1 - \frac{C(R_r/\operatorname{tr}(\widetilde{\sigma}_r), \alpha)}{2}\right) \cdot (y_r')^2 = 1 - \frac{2}{d} \sum_{s=1}^t y_s^2.
\end{equation*}
Letting
\begin{equation*}
    A_r = \frac{\operatorname{tr}(\widetilde{\sigma}_r)}{R_r^2} \left(1 - \frac{C(R_r/\operatorname{tr}(\widetilde{\sigma}_r), \alpha)}{2}\right),
\end{equation*}
we obtain
\begin{equation}\label{Equation12}
\sum_{r=1}^t A_r \cdot (y_r')^2 =  \sum_{s=1}^t y_s^2.
\end{equation}
From $y'_r = \sum_{s=1}^t c_{r,s} y_s$, we expand the square term
\begin{equation*}
    A_r (y_r')^2 = A_r \left( \sum_{s=1}^t c_{r,s}^2 y_s^2 + 2 \sum_{1 \le i < j \le t} c_{r,i} c_{r,j} y_i y_j \right).
\end{equation*}
Substituting this expression into Eq.~(\ref{Equation12}),
\begin{equation}\label{Equation13}
    \sum_{s=1}^t \left( \sum_{r=1}^t A_r c_{r,s}^2 - 1 \right) y_s^2
    + 2 \sum_{1 \le i < j \le t} \left( \sum_{r=1}^t A_r c_{r,i} c_{r,j} \right) y_i y_j = 0.
\end{equation}

Since Eq. (\ref{Equation13}) holds identically for all real parameters
$y_1, y_2, \dots, y_t$, the coefficients of all distinct monomials must vanish individually.
This yields the necessary and sufficient conditions
\begin{equation}\label{Equation14}
    \sum_{r=1}^t A_r c_{r,s}^2 = 1,\quad \forall\ s = 1, 2, \dots, t,
\end{equation}
and
\begin{equation}\label{Equation15}
    \sum_{r=1}^t A_r c_{r,i} c_{r,j} = 0,\quad \forall\ 1 \le i < j \le t.
\end{equation}

Since Eq.~(\ref{Equation14}) and Eq.~(\ref{Equation15}) must hold identically, $A_r$ is a constant. Clearly, $\operatorname{tr}(\widetilde{\sigma}_r)$ and $f(R_r/\operatorname{tr}(\widetilde{\sigma}_r), \alpha)$ are functions of the input-state parameters, so it is impossible for them to always maintain the same ratio. Therefore, if $A_r$ is a constant, both $\operatorname{tr}(\widetilde{\sigma}_r)$ and $f(R_r/\operatorname{tr}(\widetilde{\sigma}_r), \alpha)$ must be constants.
This implies that every output state is a pure state. In this case, $R_r = \operatorname{tr}(\widetilde{\sigma}_r)$ and $f(R_r/\operatorname{tr}(\widetilde{\sigma}_r), \alpha) = 1$.
Given that the output state is always pure, there exists at most one $s$ such that $\Phi_{r,s} \neq 0$. Otherwise, if there exist two distinct indices $s_1 \neq s_2$ with $\Phi_{r,s_1} \neq 0$ and $\Phi_{r,s_2} \neq 0$, then $\sigma_r = \Phi_{r,s_1}(\widetilde{\rho}_{s_1}) + \Phi_{r,s_2}(\widetilde{\rho}_{s_2})$ would be a convex combination of two non-zero positive semi-definite matrices, hence necessarily a mixed state, which contradicts the pure state assumption.

Denote this unique $s$ by $\Xi(r)$. Then
\begin{equation*}
    \widetilde{\sigma}_r = \Phi_{r,\Xi(r)}(\widetilde{\rho}_{\Xi(r)}).
\end{equation*}
Since $\widetilde{\sigma}_r$ is a pure qubit state,
$\Phi_{r,\Xi(r)}$ is a real channel mapping any pure qubit state to
a pure state. By Theorem 1, there exists a unique $2\times2$ real
orthogonal matrix $U_r$ such that
\begin{equation*}
    \Phi_{r,\Xi(r)}(X) = U_r X U_r^T.
\end{equation*}
On the other hand, by Lemma 6, a channel preserving $X$-state admits
a Kraus representation whose permuted operators contain at most one
nonzero $2\times2$ block in each column. Combining with the fact
that every output block here is produced by a unitary operation, the
whole channel $\Phi$ must be a single real unitary operation
$\Phi(\rho)=U\rho U^\dagger$, and $P_{\eta(d)} U
P_{\eta(d)}^\dagger$ contains exactly one nonzero $2\times2$
orthogonal block in each row and each column. $\hfill\qedsymbol$

\end{document}